\documentclass[%
  aps,prl,            
  reprint,            
  superscriptaddress, 
  amsmath,amssymb,    
  floatfix,           
  longbibliography,   
]{revtex4-2}

\usepackage{graphicx}
\usepackage{bm}
\usepackage[colorlinks=true,allcolors=blue]{hyperref}

\graphicspath{{figures/}}

\newcommand{\prlsection}[1]{\textit{#1}---}
\newcommand{\prlappendixnumbering}[1]{%
  \setcounter{equation}{0}%
  \renewcommand{\theequation}{#1\arabic{equation}}%
  \renewcommand{\theHequation}{#1.\arabic{equation}}}

\newcommand{\dd}{\mathrm{d}}
\renewcommand{\Re}{\operatorname{Re}}

\newcommand{\Kn}{\mathrm{Kn}}

\newcommand{\df}{\mathcal{F}}
\newcommand{\mom}[1]{\langle #1 \rangle}
\newcommand{\pd}[2]{\frac{\partial #1}{\partial #2}}

\newcommand{\sq}{\beta}
\newcommand{\iu}{\mathrm{i}}

\newcommand{\expo}{\hat{\phi}}

\begin{document}

\title{Affordable Quartic Maximum-Entropy Moment Closures for CFD}

\author{Benoit J. Allard}
\email[Contact author: ]{benoit.allard@uottawa.ca}
\affiliation{Department of Mechanical Engineering, University of Ottawa,
  Ottawa, Ontario K1N 6N5, Canada}
\author{James G. McDonald}
\affiliation{Department of Mechanical Engineering, University of Ottawa,
  Ottawa, Ontario K1N 6N5, Canada}

\date{\today}

\begin{abstract}
The fourteen-moment maximum-entropy closure models nonequilibrium gases with
symmetric hyperbolic equations that dissipate entropy. It has been intractable
for three decades: moment inversion, an iterative optimization, requires
three-dimensional velocity integrals at every point in space and time. We use a
Hubbard-Stratonovich transformation to express the distribution function exactly
as a superposition of complex Gaussians, reducing each integral to one
dimension. Inversion becomes about $10^5$ times faster than direct cubature, and
a rarefied lid-driven cavity flow shows it to be tractable.
\end{abstract}

\maketitle

\prlsection{Introduction}In kinetic theory, a gas is described by the
distribution function, $\df(x_i, v_i, t)$, which obeys the Boltzmann
equation~\cite{Cercignani1988}. Solving the Boltzmann equation, which is six
dimensional, is prohibitively
costly~\cite{Struchtrup2005,StruchtrupTorrilhon2003}. Many flows are predicted
instead from a few velocity integrals of $\df$ called moments, typically
density, velocity, and temperature. However, each moment's evolution involves a
higher moment, so any finite set must be closed by estimating the
next~\cite{Grad1949}. The Navier-Stokes equations are one such closure, valid
only when the Knudsen number, the distance a molecule travels between collisions
divided by the size of the flow, is small~\cite{ChapmanCowling1970}. The Knudsen
number grows in rarefied gas and in tiny geometries. In both cases,
Navier-Stokes fails for the same reason: the details of gas-particle motion
become relevant~\cite{Struchtrup2005,Torrilhon2016}. One remedy is to track more
moments, such as stress and heat flux. This is often far cheaper than direct
simulation Monte Carlo (DSMC)~\cite{Bird1994}. Grad first proposed such
extensions~\cite{Grad1949}, closing the equations with a Hermite expansion of
$\df$ about the Maxwellian. The truncated expansion is not positive, however,
and the equations are hyperbolic only for small departures from
equilibrium~\cite{Struchtrup2005,MullerRuggeri1998,Torrilhon2000}; where
hyperbolicity is lost, initial-value problems are ill posed~\cite{Metivier2005}.

Alternative moment closures have been
proposed~\cite{FoxLaurentVie2018,AbdelmalikVanBrummelen2016,%
StruchtrupTorrilhon2003}. One of particular interest selects, among all
distributions with the retained moments, the one of maximum
entropy~\cite{Jaynes1957}. The principle entered kinetic theory with Kogan and
with Dreyer~\cite{Kogan1969,Dreyer1987} and was developed by M\"uller and
Ruggeri~\cite{MullerRuggeri1998} and by Levermore, as a hierarchy of
closures~\cite{Levermore1996}. The maximizer is the exponential of a polynomial
in $v_i$; it is positive, and the resulting moment equations are symmetric
hyperbolic and dissipate entropy~\cite{MullerRuggeri1998,Levermore1996}. Beyond
the ten-moment Gaussian closure~\cite{LevermoreMorokoff1998}, the smallest
member with a heat flux has 14 moments and the exponential of a quartic
polynomial as its distribution. Unfortunately, its closing fluxes cannot be
written in closed form~\cite{McDonald2013a}. They require a moment inversion: an
ill-conditioned convex optimization in every cell at every time step, each
iteration demanding three-dimensional velocity integrals. This inversion
dominates the cost of a flow
computation~\cite{AlldredgeHauckTits2012,AlldredgeHauckOLearyTits2014,%
GarrettHauckHill2015,McDonald2013,SchaererBansalTorrilhon2017}. Improved
quadrature and
optimization~\cite{LeTallecPerlat1997,Abramov2007,AlldredgeHauckTits2012,%
AlldredgeHauckOLearyTits2014,GarrettHauckHill2015,SchaererBansalTorrilhon2017,%
Zheng2023} have reduced this cost but not removed it. Closed-form approximations
avoid it at the price of the entropy structure of the exact
closure~\cite{McDonald2013a,McDonald2013}, and learned
closures~\cite{Schotthofer2022,PorteousLaiuHauck2023} replace the closure by a
surrogate. Three decades after it was proposed, the fourteen-moment closure
remains computationally intractable for practical flows.

In this Letter, we show that the fourteen-moment distribution can be written,
exactly, as a superposition of Gaussians with complex coefficients, by a
Hubbard-Stratonovich (HS) transformation~\cite{Stratonovich1957,Hubbard1959}.
Every moment of the distribution function then becomes a one-dimensional contour
integral of closed-form complex-Gaussian moments. A moment-inversion kernel
based on this transformation is about $10^5$ times faster than adaptive cubature
in velocity space. We then use this kernel to solve a two-dimensional rarefied
lid-driven cavity flow. The closure, inverted in every cell, recovers the
counter-gradient heat flux predicted by DSMC~\cite{JohnGuEmerson2010}, which the
Navier-Stokes equations cannot.

\prlsection{Moment equations}The distribution function $\df$ is the density of
the gas particles in phase space. We write $\mom{w \df}$ for the integral of $w
\df$ over all velocities, with $w$ a polynomial weight, and imply summation over
repeated indices. The raw moments are $U_{ij \cdots} = \mom{v_i v_j \cdots
\df}$, of which $U_0 = \mom{\df}$, $U_i$, and $U_{ii}/2$ are the number,
momentum, and energy densities. The moment of the Boltzmann equation with the
weight $w$ results in Maxwell's equation of change,
\begin{equation}
  \pd{}{t} \mom{w \df} + \pd{}{x_k} \mom{v_k w \df}
  = \mom{w \, \frac{\delta \df}{\delta t}} ,
  \label{eq:moment-system}
\end{equation}
written in the absence of external forces, where $\delta \df / \delta t$ is the
collision term. A moment method solves Eq.~(\ref{eq:moment-system}) for a finite
set of weights, producing a system that is never closed, since the flux of each
moment is a moment of one higher degree. The fourteen-moment closure retains
$U_a = \left[ U_0, U_i, U_{ij}, U_{ijj}, U_{iijj} \right]^\text{T}$, with the
weights $w_a = \left[1, v_i, v_i v_j, v_i v^2, v^4\right]^\text{T}$, where $v^2
= v_k v_k$. Their fluxes contain $U_{ijk}$, $U_{ijkk}$, and $U_{ijjkk}$, which
the retained moments do not determine.

\prlsection{Maximum-entropy closure}The closure takes, among all distributions
with the known moments, the one of maximum Boltzmann entropy, $-\mom{\df \ln \df
- \df}$~\cite{Levermore1996}. Imposing each moment constraint through a Lagrange
multiplier $\alpha_a$, indexed per the moment it constrains, makes $\ln \df$ a
linear combination of the weights~\cite{Levermore1996},
\begin{equation}
  \df = \exp \bigl(
    \alpha_0
    + \alpha_i v_i
    + \alpha_{ij} v_i v_j
    + \alpha_{ijj} v_i v^2
    + \alpha_{iijj} v^4
  \bigr) ,
  \label{eq:distribution}
\end{equation}
which is integrable for $\alpha_{iijj} < 0$. For imposed $U_a$, the multipliers
minimize the dual function $L = \mom{\df} - \alpha_a U_a$~\cite{Levermore1996},
whose gradient and Hessian are
\begin{equation}
  \pd{L}{\alpha_a} = \mom{w_a \df} - U_a ,
  \qquad
  H_{ab} = \mom{w_a w_b \df} .
  \label{eq:dual-derivatives}
\end{equation}
Since $H_{ab}$ is a positive-definite moment matrix, $L$ is strictly convex: its
minimizer is unique where it exists and is sought by Newton iteration.
Each entry of Eq.~(\ref{eq:dual-derivatives}) is an integral of a
quartic exponential over the three dimensions of velocity, with a weight of
degree up to four in the gradient and up to eight in the Hessian, recomputed at
every iteration, in every cell, and at every time step.

\prlsection{Realizability}Since the span of the 14 weights is closed under
translation and uniform scaling of $v_i$, the closure need only be evaluated for
the moments $m_{ij \cdots}$ of the peculiar velocity $v_i - U_i / U_0$ in units
where $m_0 = 1$ and $m_{kk} = 3$, in which Eqs.~(\ref{eq:distribution})
and~(\ref{eq:dual-derivatives}) are written from here on. A state is then the
variance $\theta_{ij} = m_{ij}$, the skewness $q_i = m_{ijj}$, and the kurtosis
$r = m_{iijj}$. The equilibrium Maxwellian has $\theta_{ij} = \delta_{ij}$, $q_i
= 0$, and $r = 15$.

The closure is singular at two boundaries of this state space. The first is the
boundary of realizability. A state is realizable if its moments are those of a
non-negative distribution, which requires $r \geq 9 + q_i \theta^{-1}_{ij}
q_j$~\cite{McDonald2013}. As this boundary is approached, $\df$ concentrates on
a spherical shell of vanishing thickness and $H_{ab}$ tends to a singular
matrix. The second lies inside the realizable set: Junk~\cite{Junk1998} showed
that the dual function has no minimizer on the Junk space~\cite{McDonald2013},
\begin{equation}
  q_i = 0 , \qquad r > 9 + 2 \theta_{ij} \theta_{ij} ,
  \label{eq:junk-space}
\end{equation}
of states without skewness and with a kurtosis above the Gaussian value. Close
to it, $\df$ is a Gaussian core with a faint bump at a speed of order
$(-\alpha_{iijj})^{-1/2}$; the high-degree entries of $H_{ab}$ are dominated by
the bump, and its condition number grows without bound. Because the Maxwellian
lies on the edge of this space, even small departures from equilibrium are
affected. At both boundaries, quadrature in velocity space must resolve a
vanishing feature, the shell or the bump, and the Newton iteration fails where
it does not.

\prlsection{Hubbard-Stratonovich transformation}The polynomial of
Eq.~(\ref{eq:distribution}) exceeds the second degree only in its last two
terms. These can be written as a perfect square with a quadratic remainder,
\begin{align}
  \alpha_{ijj} v_i v^2 + \alpha_{iijj} v^4
  &= \alpha_{iijj} \sq^2
     - \frac{\alpha_{ikk} \alpha_{jll}}{4 \alpha_{mmnn}} v_i v_j ,
  \nonumber \\
  \sq &= v^2 + \frac{\alpha_{ijj} v_i}{2 \alpha_{kkll}} .
  \label{eq:complete-square}
\end{align}
The distribution is therefore the exponential of a quadratic polynomial
times $\exp(\alpha_{iijj} \sq^2)$, a Gaussian in $\sq$, since
$\alpha_{iijj} < 0$. We write this Gaussian as the inversion integral of
its two-sided Laplace transform~\cite{Widder1941},
\begin{equation}
  \exp \bigl( \alpha_{iijj} \sq^2 \bigr)
  = \int_{-\infty}^{\infty}
    \frac{e^{-s^2 / (4 \alpha_{iijj})}}{\sqrt{-4 \pi \alpha_{iijj}}} \,
    e^{-s \sq} \, \dd \kappa ,
  \label{eq:hs-identity}
\end{equation}
where $s = \gamma + \iu \kappa$ is a complex auxiliary variable. The
transform exists for every complex $s$, so that the line of integration
may be any line $\Re s = \gamma$~\cite{Widder1941}. On the left $\sq$ is
squared, so that the exponent is quartic in $v_i$; on the right it appears
to the first power: the quartic term has been exchanged, not approximated,
for the integral over $\kappa$. This is the HS
transformation~\cite{Stratonovich1957,Hubbard1959,MagnenRivasseau2008,%
Benedetti2024}.
Collecting the powers of $v_i$ gives
\begin{equation}
  \df = \frac{1}{\sqrt{-4 \pi \alpha_{kkll}}}
  \int_{-\infty}^{\infty}
  \exp \bigl(
    \hat{\alpha}_0
    + \hat{\alpha}_i v_i
    + \hat{\alpha}_{ij} v_i v_j
  \bigr) \, \dd \kappa ,
  \label{eq:superposition}
\end{equation}
with the coefficients
\begin{align}
  \hat{\alpha}_0
  &= \alpha_0 - \frac{s^2}{4 \alpha_{iijj}} ,
  \qquad
  \hat{\alpha}_i
  = \alpha_i - \frac{s \, \alpha_{ijj}}{2 \alpha_{kkll}} ,
  \label{eq:hatted-scalar-vector} \\
  \hat{\alpha}_{ij}
  &= \alpha_{ij}
     - \frac{\alpha_{ikk} \alpha_{jll}}{4 \alpha_{mmnn}}
     - s \, \delta_{ij} .
  \label{eq:hatted-tensor}
\end{align}
Equation~(\ref{eq:superposition}), the central result, writes the
fourteen-moment distribution, exactly, as a superposition of Gaussians, one for
each $\kappa$, whose coefficients are complex, because $s$ is. The real part of
$s$ enters the quadratic term of each exponent as $-\gamma v^2$, an isotropic
damping, and a Gaussian decays in every direction of velocity space only when
$\gamma > \lambda_3$, where $\lambda_1 \leq \lambda_2 \leq \lambda_3$ are the
eigenvalues of $\alpha_{ij} - \alpha_{ikk} \alpha_{jll} / (4 \alpha_{mmnn})$.

For such $\gamma$, integrals over velocity may be carried inside the
integral over $\kappa$, where they act on the Gaussian alone,
\begin{align}
  \mom{v_i v_j \cdots \df}
  &= \frac{1}{\sqrt{-4 \pi \alpha_{kkll}}}
     \int_{-\infty}^{\infty} \hat{U}_{ij \cdots} \, \dd \kappa ,
  \nonumber \\
  \hat{U}_{ij \cdots}
  &= \mom{v_i v_j \cdots
       \exp \bigl(
         \hat{\alpha}_0
         + \hat{\alpha}_m v_m
         + \hat{\alpha}_{mn} v_m v_n
       \bigr)} .
  \label{eq:hs-moments}
\end{align}
Each $\hat{U}_{ij \cdots}$ is a moment of the anisotropic Gaussian of the
ten-moment closure~\cite{LevermoreMorokoff1998}, with the variance
$\hat{\theta}_{ij}$, the mean $\hat{u}_i$, and the density $\hat{U}_0$
given by
\begin{align}
  \hat{\theta}_{ij}
  &= -\frac{1}{2} \hat{\alpha}^{-1}_{ij} ,
  \qquad
  \hat{u}_i = -\frac{1}{2} \hat{\alpha}^{-1}_{ij} \hat{\alpha}_j ,
  \label{eq:gaussian-variance-mean} \\
  \hat{U}_0
  &= (2 \pi)^{3/2} \bigl( \det \hat{\theta}_{ij} \bigr)^{1/2}
     \exp \bigl(
       \hat{\alpha}_0
       - \tfrac{1}{4} \hat{\alpha}_i \hat{\alpha}^{-1}_{ij} \hat{\alpha}_j
     \bigr) .
  \label{eq:gaussian-density}
\end{align}
Every other moment is $\hat{U}_0$ times a polynomial in $\hat{u}_i$ and
$\hat{\theta}_{ij}$, beginning with $\hat{U}_i = \hat{U}_0 \hat{u}_i$ and
$\hat{U}_{ij} = \hat{U}_0 ( \hat{\theta}_{ij} + \hat{u}_i \hat{u}_j )$. Higher
moments follow by Gaussian integration by parts~\cite{Stein1981}. The velocity
integral behind every entry of Eq.~(\ref{eq:dual-derivatives}) is thus done in
closed form, and the same values of $s$ serve all moments of degree up to eight
of $H_{ab}$.

\begin{figure}
  \begin{tabular}{@{}c@{}}
    \includegraphics{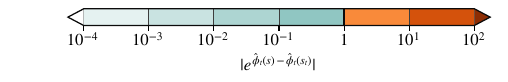} \\
    \includegraphics{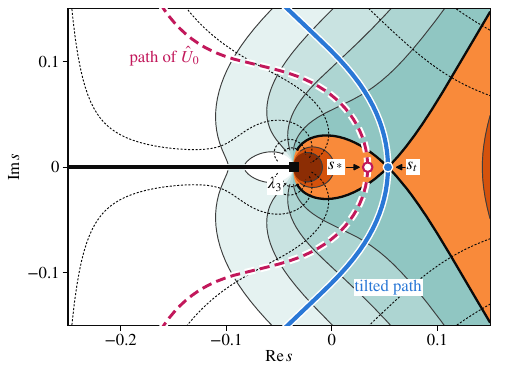} \\
    (a) Super-Gaussian: $\theta_{ij} = \delta_{ij}$, $q_i = (1, 0, 0)$,
    $r = 18$ \\
    \includegraphics{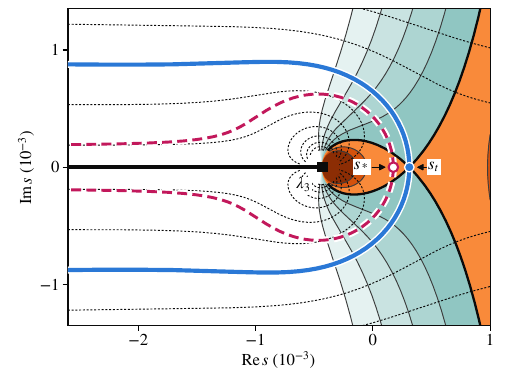} \\
    (b) Near Junk: $\theta_{ij} = \delta_{ij}$, $q_i = (0.07, 0, 0)$, $r = 18$\\
  \end{tabular}
  \caption{\label{fig:path}The plane of $s$. Shading: the modulus of the tilted
  function $e^{\expo_t} = \hat{U}_0 \prod_k (s - \lambda_k)^{-t_k}$ relative to
  its value at its saddle point $s_t$ (filled circle); thin solid lines:
  constant modulus; thin dashed lines: constant phase. The branch point
  $\lambda_3$ (square; $\lambda_1 = \lambda_2$ lies outside the frame) and its
  cut (black bar). The tilted path (thick, solid) leaves $s_t$, and the path of
  $\hat{U}_0$ alone (thick, dashed) its saddle point $s_*$ (open circle).}
\end{figure}

\prlsection{Steepest-descent quadrature}Equation~(\ref{eq:hs-moments}) leaves
one integral over $\kappa$ for every moment, and each integrand is $\hat{U}_0$
times a polynomial in $\hat{u}_i$ and $\hat{\theta}_{ij}$. Each term is
singular at the eigenvalues $\lambda_k$, where $\hat{\theta}_{ij}$ diverges:
these are branch points, with cuts that run to the left
(Fig.~\ref{fig:path}). By Cauchy's
theorem~\cite{AblowitzFokas2003}, the line $\Re s = \gamma$ may be deformed,
without changing the integrals, into any path that crosses no cut and runs to
infinity where the integrands decay~\cite{WeidemanTrefethen2007}. We integrate
along the steepest-descent path of $\hat{U}_0$~\cite{Debye1909} using a
trapezoidal rule, which converges
geometrically~\cite{GilSeguraTemme2002,TrefethenWeideman2014}. By the
Cauchy-Riemann equations, this is a path of constant phase, along which the
integrand decays fastest~\cite{Witten2011,MukherjeeCristoforetti2014}. On the
real axis to the right of $\lambda_3$, all integrands are real; along the
steepest-descent path, $\hat{U}_0$ thus remains real.

However, higher-moment integrals do not share the same steepest-descent path.
The path of $\hat{U}_0$ may turn toward a branch point (Fig.~\ref{fig:path},
dashed), and $\hat{U}_0$ remains real and well behaved on it. The higher-order
integrands oscillate on this path. Their polynomials in $\hat{u}_i$ and
$\hat{\theta}_{ij}$ grow toward the branch points faster the higher the degree.
A path that passes near a branch point, benign for $\hat{U}_0$, can therefore
amplify the higher-order integrands catastrophically. We evaluate every moment
on one path, as Helstrom did for a pair of integrals~\cite{HelstromTAES1983},
and tilt that path: we follow the steepest-descent path of $\hat{U}_0 \prod_k (s
- \lambda_k)^{-t_k}$, whose factors grow toward the branch points as the
polynomials do, and so keep the path away from them. We give a heuristic for the
exponents $t_k \geq 0$ in Appendix~A. The tilted path (Fig.~\ref{fig:path},
solid) is consequently not the steepest-descent path of any integrand; along it,
the aggregate oscillation of the integrands is reduced. To reduce oscillations
further, we begin the path at the minimum $s_t$ of the tilted function on the
real axis. Between $\lambda_3$ and infinity, the logarithm of the tilted
function is strictly convex and grows without bound at both ends; it therefore
has exactly one minimum. The path thus starts at a saddle point, from which the
modulus of the tilted function falls as fast as it can.

\prlsection{Moment inversion}The contour rule evaluates the gradient and Hessian
of $L$; the Newton iteration that uses them must still contend with the two
singular sets of the closure. Three ingredients, each answering one difficulty,
make it reliable over the realizable states off the Junk space. First, not every
multiplier needs to be iterated. Four relations from integration-by-parts
identities, linear in the multipliers, fix $\alpha_i$ and the trace
$\alpha_{kk}$ (Appendix~B). With $\alpha_0$ fixed by $m_0 = 1$, the iteration
acts on the remaining nine. Second, near either singular set, the Hessian is ill
conditioned. Following Abramov~\cite{Abramov2007} and Alldredge \textit{et
al.}~\cite{AlldredgeHauckOLearyTits2014}, we solve the Newton system in a basis
of polynomials orthonormal with respect to the current $\df$, in which its
matrix is the identity, whatever its condition number in the monomial basis.
Third, near the Junk space, $\alpha_{iijj}$ is close to zero, and a Newton step
can carry it through zero, where $\df$ is no longer integrable. We bound the
step so that $\alpha_{iijj}$ moves at most halfway to zero (Appendix~C, which
also gives the starting guess).

\begin{figure*}
  \begin{tabular}{@{}c@{}c@{}c@{}c@{}}
    \includegraphics{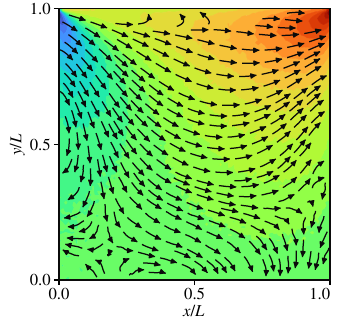} &
    \includegraphics{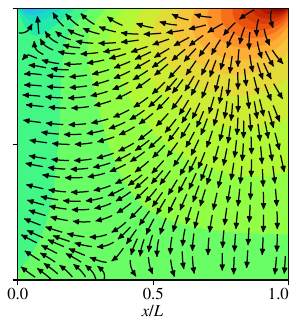} &
    \includegraphics{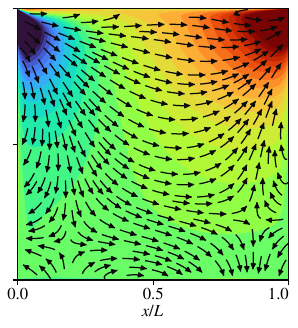} &
    \includegraphics{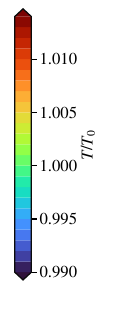} \\
    (a) DSMC & (b) Navier-Stokes & (c) Fourteen-moment closure & \\
  \end{tabular}
  \caption{\label{fig:cavity}Lid-driven cavity at $\Kn = 0.08$; the lid, at
  $y = L$, moves toward positive $x$. Shading: temperature $T / T_0$; arrows:
  heat-flux streamlines. (a) DSMC by S. Boccelli~\cite{Boccelli2026}.
  (b) Navier-Stokes solution by W. Morin~\cite{Morin2026}, with first-order
  Maxwell slip and temperature jump~\cite{Maxwell1879}. (c) The fourteen-moment
  closure using $\sigma_\mathrm{min} = 0.1$.}
\end{figure*}

\prlsection{Inversion benchmark}To measure what the transformation gains, we
compare our inversion with the same inversion done by direct cubature in
velocity space. The two share every ingredient of the previous section and a
backtracking line search on $L$; they differ only in how the integrals of
Eq.~(\ref{eq:dual-derivatives}) are evaluated, and both are held to the same
tolerances (Appendix~D).

The states are drawn at random, $250$ in each of four families: sub-Gaussian and
super-Gaussian states, whose kurtosis lies below or above the Gaussian value,
and states near the Junk space and near the boundary of realizability. All
$1000$ inversions converged with both quadratures, in the same number of Newton
steps for every state. Against a reference, the same cubature refined further,
every residual is below $10^{-8}$, the multipliers of either inversion are in
error by at most $4 \times 10^{-6}$, and $H_{ab}$ by at most $4 \times 10^{-10}$
for the contour rule and $2 \times 10^{-8}$ for the cubature. At equal
tolerances, the cubature takes about $10^5$ times longer than the contour rule,
both in the median and in the 90th percentile over the states of each family
(Table~\ref{tab:benchmark}). This makes the inversion affordable for practical
use.

\begin{table}
  \caption{\label{tab:benchmark}Inversion time, median and 90th percentile,
  of $250$ random states per family by the contour rule (HS) and by direct
  cubature in velocity space (VS). $N$: median number of integrand evaluations
  per evaluation of the moments.}
  \begin{ruledtabular}
    \begin{tabular}{lcccccc}
      Family             & \multicolumn{2}{c}{HS time (ms)}
                         & \multicolumn{2}{c}{VS time (s)}
                         & \multicolumn{2}{c}{$N$} \\
                         & Median & 90th  & Median & 90th & HS & VS \\
      \hline
      Sub-Gaussian       & 0.091  & 0.14  & 9.6    & 16   & 37
                         & $1.1 \times 10^7$ \\
      Super-Gaussian     & 0.21   & 0.26  & 19     & 26   & 41
                         & $1.1 \times 10^7$ \\
      Near Junk          & 0.68   & 1.0   & 60     & 92   & 41
                         & $9.0 \times 10^6$ \\
      Near realizability & 0.075  & 0.092 & 18     & 23   & 39
                         & $1.3 \times 10^7$ \\
    \end{tabular}
  \end{ruledtabular}
\end{table}

\prlsection{Cavity flow}To show the closure in use, we compute a lid-driven
cavity flow, previously studied by John, Gu, and
Emerson~\cite{JohnGuEmerson2010}. A square cavity of side $L$ holds argon at
$T_0 = 273$~K; its top wall slides along itself at 50~m/s, the other three walls
are at rest, and all four are held at $T_0$ and reflect molecules diffusely. The
Knudsen number is $\Kn = \mu_0 / (\rho_0 \sqrt{R T_0} \, L) = 0.08$, with
$\mu_0$ the viscosity of argon at $T_0$, $\rho_0$ its initial density, and $R$
its gas constant.

We solve the fourteen-moment equations in two space dimensions, with all
three velocity components, by a first-order finite-volume method on $1024
\times 1024$ cells that calls our inversion once per cell and Runge-Kutta
stage (Appendix~E). Collisions follow the ellipsoidal-statistical model of
Holway~\cite{Holway1966}, with the Prandtl number $2/3$ of a monatomic gas.

At a diffuse wall, arriving molecules have the distribution $\df$ of the
adjacent cell~\cite{Cercignani1988}. The wall flux thus requires half-moments of
$\df$, over the velocities directed into the wall, which the transformation also
gives exactly: in Eq.~(\ref{eq:hs-moments}), each $\hat{U}_{ij \cdots}$ becomes
the half-moment of the same complex Gaussian, known in closed form through the
complementary error function. We accumulate these on the contour already
integrated for the whole moments.

Near the Junk space, the closing fluxes become singular and the wave
speeds grow without bound~\cite{McDonald2013}, so that the time step of an
explicit scheme collapses~\cite{BoccelliKaufmannMaginMcDonald2024}. As
McDonald and Torrilhon~\cite{McDonald2013} and Boccelli \textit{et
al.}~\cite{BoccelliKaufmannMaginMcDonald2024} did for interpolative
closures, we bound their parameter $\sigma$, which runs from $\sigma = 0$ on
the Junk space to $\sigma = 1$ on the boundary of realizability, from
below by $\sigma_\mathrm{min} = 0.1$: where
$\sigma < \sigma_\mathrm{min}$, the fluxes and wave speeds are evaluated at
the state whose kurtosis is lowered, at fixed skewness, until
$\sigma = \sigma_\mathrm{min}$, but not below its Gaussian value. The state
itself is not changed, and elsewhere the closure is exact.

Figure~\ref{fig:cavity} compares the fourteen-moment temperature contours and
heat-flux streamlines with those of a DSMC solution by
S. Boccelli~\cite{Boccelli2026} and of a Navier-Stokes solution by
W. Morin~\cite{Morin2026} (Appendix~E). Near the two ends of the lid, the
temperature extrema of the closure are more pronounced than those of DSMC; away
from them, the two temperature fields are close. In DSMC
[Fig.~\ref{fig:cavity}(a)], a cold region forms in the corner that the lid
leaves, and a hot region fills the corner that it approaches. More
importantly, heat flows from colder to hotter gas. The fourteen-moment solution
[Fig.~\ref{fig:cavity}(c)] has the same isotherm structure, and its heat-flux
streamlines follow the same course. The Navier-Stokes solution
[Fig.~\ref{fig:cavity}(b)] also has a cold and a hot corner, but its cold region
lines the wall, and its heat flux, bound to Fourier's law, runs down the
temperature gradient.
To our knowledge, this is the first two-dimensional flow computed with the
fourteen-moment maximum-entropy closure evaluated by moment inversion rather
than approximated. This demonstrates that it can now be done.

\prlsection{Conclusion}For three decades, the fourteen-moment maximum-entropy
closure has offered what Grad's equations lack, a positive distribution and
symmetric hyperbolic equations that dissipate entropy, at the price of
three-dimensional velocity integrals in every cell and at every time step. To
keep the closure was to pay that price, by direct quadrature; to avoid it, by
closed-form or learned approximation, was to forfeit the closure. A
Hubbard-Stratonovich transformation removes the price itself: it writes the
fourteen-moment distribution exactly as a superposition of Gaussians, so that
every moment of the closure is one contour integral of closed-form expressions.
The inversion built on it is about $10^5$ times faster than direct cubature at
the same accuracy (Table~\ref{tab:benchmark}), and it renders the closure
affordable, inverted in every cell, for a two-dimensional rarefied flow, where
it reproduces the counter-gradient heat flux that DSMC predicts and the
Navier-Stokes equations cannot. The transformation requires only that the cubic
and quartic terms of the exponent combine into a single square of a quadratic
polynomial, so it serves this closure wherever it is used, from rarefied gas
dynamics~\cite{BoccelliKaufmannMaginMcDonald2024} to plasma
physics~\cite{BoccelliGirouxMaginGrothMcDonald2020}, and quartic exponential
families of this form beyond kinetic theory. For the smallest member of the
maximum-entropy hierarchy with a heat flux, the cost is now one contour
integral. The natural next steps are three-dimensional and high-speed flows, and
polyatomic gases, whose closure has more moments but keeps the single square.

\begin{acknowledgments}
\prlsection{Acknowledgments}This work was supported by the Natural Sciences and
Engineering Research Council of Canada through Discovery Grant
No.~RGPIN-2020-06295 (J.G.M.) and a Postgraduate Scholarship--Doctoral (B.J.A.).
We thank Stefano Boccelli for providing the DSMC solution, computed with the
SPARTA code~\cite{Plimpton2019}, and William Morin for providing the
Navier-Stokes solution. Computations were performed on the Trillium
supercomputer at the SciNet HPC Consortium and on the Rorqual cluster operated
by Calcul Qu\'ebec. SciNet is funded by Innovation, Science and Economic
Development Canada; the Digital Research Alliance of Canada; the Ontario
Research Fund: Research Excellence; and the University of Toronto. This research
was enabled in part by support provided by Compute Ontario, Calcul Qu\'ebec, and
the Digital Research Alliance of Canada.
\end{acknowledgments}

B.J.A.: conceptualization, methodology, software, validation, formal analysis,
investigation, visualization, writing---original draft, and writing---review and
editing. J.G.M.: conceptualization, supervision, funding acquisition, and
writing---review and editing.

During the preparation of this Letter, the authors used Claude Fable 5.2 and
Claude Opus 5.5 (Anthropic) to assist in writing and debugging the simulation,
benchmark, and plotting code, and in revising and proofreading the Letter. The
authors directed the use of these tools, verified and edited their output as
needed, and take full responsibility for the content of the Letter.

%

\appendix

\section*{End Matter}

\prlappendixnumbering{A}
\prlsection{Appendix A: Exponents of the tilt}Every integrand of
Eq.~(\ref{eq:hs-moments}) is $\hat{U}_0$ times a polynomial in $\hat{u}_i$ and
$\hat{\theta}_{ij}$, and all are singular at the branch points, $\lambda_k$.
Since $s$ enters $\hat{\alpha}_{ij}$ only as $-s \delta_{ij}$
[Eq.~(\ref{eq:hatted-tensor})], the principal axes of $\hat{\theta}_{ij} =
-\hat{\alpha}^{-1}_{ij} / 2$ do not depend on $s$. Along axis~$k$, denoted by
the subscript $(k)$, the Gaussian at $s$ has the variance $\hat{\theta}_{(k)} =
1 / [2 (s - \lambda_k)]$ and the mean $\hat{u}_{(k)} = \hat{\alpha}_{(k)}
\hat{\theta}_{(k)}$, where $\hat{\alpha}_{(k)}$ is linear in $s$
[Eq.~(\ref{eq:hatted-scalar-vector})]. Both generally diverge as $(s -
\lambda_k)^{-1}$. The polynomial of a moment of degree $2 T$ has terms with up
to $2 T$ factors of $\hat{u}_i$ or $T$ of $\hat{\theta}_{ij}$, so it can diverge
as fast as $(s - \lambda_k)^{-2 T}$. The path of $\hat{U}_0$ ignores this
growth: benign for $\hat{U}_0$, it may pass near a branch point and produce
catastrophic oscillations in the integrands of high degree. The tilt anticipates
the growth by raising the factor $(s - \lambda_k)^{-1/2}$ of $(\det
\hat{\theta}_{ij})^{1/2}$ in $\hat{U}_0$ [Eq.~(\ref{eq:gaussian-density})] to
$(s - \lambda_k)^{-1/2 - t_k}$. This weighting adds no zero, at which a path of
steepest descent would terminate.

We set the exponents for moments of degree $2 T$ and model their growth by the
$T$th power of the second moment. At the minimum $s_*$ of $\hat{U}_0$ on the
real axis, we match the growth of $\prod_k (s - \lambda_k)^{-t_k}$ toward each
branch point to that of $(\hat{U}_{ii} / \hat{U}_0)^T$. Since $\hat{U}_{ii} /
\hat{U}_0 = \sum_k [\hat{\theta}_{(k)} + \hat{u}_{(k)}^2]$, where
$\hat{\theta}_{(k)} \propto (s - \lambda_k)^{-1}$ and, with $\hat{\alpha}_{(k)}$
held at its value at $s_*$, $\hat{u}_{(k)}^2 \propto (s - \lambda_k)^{-2}$,
\begin{align}
  t_k
  &= -T \, \frac{\partial \ln (\hat{U}_{ii} / \hat{U}_0)}
                {\partial \ln (s - \lambda_k)}
  \nonumber \\
  &= T \, \frac{\hat{\theta}_{(k)} + 2 \hat{u}_{(k)}^2}
               {\hat{\theta}_{ii} + \hat{u}_i \hat{u}_i} ,
  \qquad
  s = s_* .
  \label{eq:tilt}
\end{align}
We take $T = 2$, which corresponds to moments of degree four, the highest degree
in the gradient of $L$.

\prlappendixnumbering{B}
\prlsection{Appendix B: Reduction by parts}Because $w \df$ vanishes at large
speed for any polynomial weight, $w$, the integral of its derivative over all
velocities is zero:
\begin{equation}
  \mom{\pd{(w \df)}{v_i}} = 0 .
  \label{eq:parts-divergence}
\end{equation}
Integrating by parts moves the derivative from $\df$ to $w$,
\begin{equation}
  \mom{w \pd{\df}{v_i}} = -\mom{\pd{w}{v_i} \df} .
  \label{eq:parts-identity}
\end{equation}
By Eq.~(\ref{eq:distribution}), $\partial \df / \partial v_i$ is $\df$ times
the derivative of its polynomial, so that the left side expands term by term
in the multipliers:
\begin{align}
  & \alpha_i \mom{w \df}
    + 2 \alpha_{ij} \mom{w v_j \df}
    + \alpha_{ikk} \mom{w v^2 \df}
  \nonumber \\
  & \quad
    + 2 \alpha_{jkk} \mom{w v_i v_j \df}
    + 4 \alpha_{jjkk} \mom{w v_i v^2 \df}
  \nonumber \\
  & \quad
    = -\mom{\pd{w}{v_i} \df} .
  \label{eq:parts-expanded}
\end{align}
The moments of $\df$ are the imposed ones: $m_0 = 1$, $m_i = 0$, $\theta_{ij}$,
$q_i$, and $r$. For $w = 1$, and for $w = v_i$ summed over $i$,
Eq.~(\ref{eq:parts-expanded}) involves only these, and gives
\begin{align}
  \alpha_i
  + (2 \theta_{ij} + 3 \delta_{ij}) \alpha_{jkk}
  + 4 \alpha_{jjkk} q_i
  &= 0 ,
  \label{eq:parts-translation} \\
  2 \alpha_{ij} \theta_{ij}
  + 3 \alpha_{ijj} q_i
  + 4 \alpha_{iijj} r
  &= -3 .
  \label{eq:parts-dilation}
\end{align}
These four relations, linear in the multipliers, eliminate $\alpha_i$ and the
trace $\alpha_{kk}$. Equation~(\ref{eq:parts-translation}) gives $\alpha_i$.
Writing $\alpha_{ij} =
\bar{\alpha}_{ij} + \alpha_{kk} \delta_{ij} / 3$, with $\bar{\alpha}_{ij}$
traceless, and using $\theta_{kk} = 3$, Eq.~(\ref{eq:parts-dilation}) gives the
trace,
\begin{equation}
  \alpha_{kk} = -\tfrac{1}{2} \bigl(
    3
    + 2 \bar{\alpha}_{ij} \theta_{ij}
    + 3 \alpha_{ijj} q_i
    + 4 \alpha_{iijj} r
  \bigr) .
  \label{eq:reduced-trace}
\end{equation}
Finally, $\alpha_0$ is fixed by $m_0 = 1$. Of the 14 multipliers, nine
remain, five of them in $\bar{\alpha}_{ij}$:
\begin{equation}
  y_A = \left[
    \bar{\alpha}_{ij}, \alpha_{ijj}, \alpha_{iijj}
  \right]^\text{T} .
  \label{eq:reduced-unknowns}
\end{equation}
The Newton iteration acts on $L$ as a function of $y_A$, whose gradient and
Hessian follow from Eq.~(\ref{eq:dual-derivatives}) by the chain rule,
\begin{align}
  g_A &= J_{aA} \bigl( \mom{w_a \df} - U_a \bigr) ,
  \nonumber \\
  H_{AB} &= J_{aA} H_{ab} J_{bB} ,
  \qquad
  J_{aA} = \pd{\alpha_a}{y_A} .
  \label{eq:reduced-derivatives}
\end{align}
The entries of $J_{aA}$ follow from the linear relations above, except its
row for $\alpha_0$, which keeps $\mom{\df} = 1$ as $y_A$ changes:
$J_{0A} = -J_{aA} \mom{w_a \df}$ (sum over $a \neq 0$). The gradient with
respect to $\alpha_0$, $\mom{\df} - U_0$, vanishes, so this row drops out of
$g_A$. No second derivative of $\alpha_a$ appears in $H_{AB}$ either, since
that of $\alpha_0$ multiplies the same vanishing gradient and every other
multiplier is linear in $y_A$. The reduced Hessian is positive
definite, and the reduced problem has the minimizer of the full one, which
satisfies Eqs.~(\ref{eq:parts-translation}) and~(\ref{eq:parts-dilation}).
This reduction is the first step of the moment inversion. The second and
third act on $g_A$ and $H_{AB}$; the polynomials that the second makes
orthonormal are $J_{aA} w_a$, the derivatives of $\ln \df$ with respect to
$y_A$.

\prlappendixnumbering{C}
\prlsection{Appendix C: Constrained Newton step}The Newton step
$\Delta y^{\mathrm{N}}_A = -H^{-1}_{AB} g_B$ minimizes the quadratic model
$g_A \Delta y_A + \tfrac{1}{2} \Delta y_A H_{AB} \Delta y_B$ of the change in
$L$ over a step $\Delta y_A$. We minimize the model under the bound
\begin{equation}
  \psi_A \Delta y_A \leq -\tfrac{1}{2} \alpha_{iijj} ,
  \label{eq:quartic-bound}
\end{equation}
where $\psi_A = \partial \alpha_{iijj} / \partial y_A$ selects the last entry of
$y_A$, so that $\alpha_{iijj}$ moves at most halfway to zero and stays negative.
Where the Newton step violates the bound, the constrained minimizer lies on its
boundary. There the gradient of the model, $g_A + H_{AB} \Delta y_B$, is
parallel to $\psi_A$, so that $\Delta y_A$ differs from the Newton step by a
multiple of $H^{-1}_{AB} \psi_B$, fixed by the equality in
Eq.~(\ref{eq:quartic-bound}):
\begin{equation}
  \Delta y_A
  = \Delta y^{\mathrm{N}}_A
    - \frac{\psi_C \Delta y^{\mathrm{N}}_C + \alpha_{iijj} / 2}
           {\psi_D H^{-1}_{DE} \psi_E} \,
      H^{-1}_{AB} \psi_B .
  \label{eq:constrained-step}
\end{equation}
This is a rank-one correction of the Newton step.

As for initialization, the iteration starts from a guess built from the state.
Below the Gaussian kurtosis, $\alpha_{iijj}$ interpolates between its limits for
an isotropic distribution: the linear response of the kurtosis near the
Maxwellian, and the thin shell at the boundary of realizability. Above it, the
distribution is a Gaussian core with a distant bump, and $\alpha_{iijj}$ is
chosen so that the bump, approximated by a narrow Gaussian about its maximum,
carries the kurtosis in excess of the Gaussian value.

\prlappendixnumbering{D}
\prlsection{Appendix D: Benchmark protocol}In the benchmark, each inversion
stops when every entry of the gradient of $L$ is below $10^{-8}$ in units of
$H_{aa}^{1/2} = \mom{w_a^2 \df}^{1/2}$ (no sum), and refines its quadrature
until two embedded rules agree to
$\varepsilon = 10^{-9}$ in the same units. The contour rule halves its step
until the rules at $h$ and $2 h$ agree. The cubature places boxes about the
maxima of $\df$ or, where $\df$ is hollow, in coordinates that flatten its
shell, and bisects the box where the rules of degrees seven and five of Genz and
Malik differ most~\cite{GenzMalik1980}, until they agree. The reference is the
same cubature, refined until its rules agree to $\varepsilon$ in the Hessian as
well, which solves every state again to a residual below $10^{-10}$. Against it,
the error of $H_{ab}$, and of each tensor of multipliers, is the Frobenius norm
of the difference relative to that of the reference. Both inversions are written
in C++ with Eigen~\cite{Eigen} and timed alike, one inversion on each core of a
fully loaded node of two $96$-core AMD EPYC $9655$ processors; each time is the
median of seven repetitions after a warm-up.

\prlappendixnumbering{E}
\prlsection{Appendix E: Cavity schemes}The DSMC solution of
Fig.~\ref{fig:cavity}(a) is computed with the SPARTA code~\cite{Plimpton2019} on
$100 \times 100$ cells, with the variable-hard-sphere collision
model~\cite{Bird1994}. The cell size and the time step are chosen to resolve the
mean free path and the collision time, respectively. Once the flow is steady,
the fields are averaged over time to reduce the statistical noise.

The Navier-Stokes solution of Fig.~\ref{fig:cavity}(b) is computed with an
in-house cell-centered finite-volume code, second-order accurate in space and
time, on $256 \times 256$ cells. Inviscid fluxes come from the approximate
Riemann solver of Harten, Lax, van Leer, and
Einfeldt~\cite{HartenLaxvanLeer1983,Einfeldt1988}, applied to states
reconstructed with MUSCL~\cite{vanLeer1979} and the van Albada
limiter~\cite{vanAlbada1982}; viscous and heat fluxes use Green-Gauss
gradients. The solution is advanced with a second-order
strong-stability-preserving Runge-Kutta scheme~\cite{ShuOsher1988}. The walls
impose Maxwell velocity slip~\cite{Maxwell1879} with thermal creep and a
Smoluchowski temperature jump~\cite{Smoluchowski1898}, in the form given by
Rana, Torrilhon, and Struchtrup~\cite{RanaTorrilhonStruchtrup2013}.

In the fourteen-moment computation, the interface fluxes are those of Harten,
Lax, and van Leer~\cite{HartenLaxvanLeer1983}, with wave speeds from the exact
flux Jacobian of the closure as used, whose eigenvalues are
real~\cite{Levermore1996}, and a two-stage strong-stability-preserving
Runge-Kutta method advances the solution~\cite{ShuOsher1988}. The collision term
is integrated exactly over the two half steps of a Strang
splitting~\cite{Strang1968}.

\end{document}